\documentclass[fleqn,usenatbib]{mnras}

\usepackage{newtxtext,newtxmath}
\usepackage[T1]{fontenc}
\usepackage[dvipsnames]{xcolor}

\DeclareRobustCommand{\VAN}[3]{#2}
\let\VANthebibliography\thebibliography
\def\thebibliography{\DeclareRobustCommand{\VAN}[3]{##3}\VANthebibliography}

\usepackage{graphicx}	
\usepackage{amsmath}	

\title[Missing metals in the Centaurus cluster]{Missing metals in the core of the Centaurus cluster}

\author[T. Plšek et al.]{
T. Plšek$^{1}$\thanks{E-mail: plsek@physics.muni.cz}, A. Majumder$^{2,3}$, N. Werner$^{1}$, F. Mernier$^{4,5,6,7}$,  A. Simionescu$^{3,8,9}$,  L. Štofanová$^{1}$
\\
$^{1}$ Department of Theoretical Physics and Astrophysics, Faculty of Science, Masaryk University, Kotlá\v{r}ská 2, Brno, Czech Republic\\
$^{2}$ Waterloo Centre for Astrophysics, University of Waterloo, 200 University Avenue West, Waterloo, Ontario N2L 3G1, Canada\\
$^{3}$ Space Research Organisation Netherlands (SRON), Niels Bohrweg 4, 2333 CA Leiden, The Netherlands\\
$^{4}$ IRAP, CNRS, Université de Toulouse, CNES, UT3-UPS, Toulouse, France\\
$^{5}$ NASA Goddard Space Flight Center, 8800 Greenbelt Rd., Greenbelt, MD 20771, USA\\
$^{6}$ Department of Astronomy, University of Maryland, 4296 Stadium Drive, College Park, MD 20742-2421, USA\\
$^{7}$ Center for Research and Exploration in Space Science and Technology, NASA/GSFC (CRESST II), Greenbelt, MD 20771, USA\\
$^{8}$ Leiden Observatory, Leiden University, PO Box 9513, 2300 RA Leiden, The Netherlands\\
$^{9}$ Kavli Institute for the Physics and Mathematics of the Universe (WPI), The University of Tokyo, Kashiwa, Chiba 277-8583, Japan
}

\date{Accepted 2026 December 4. Received 2026 November 23; in original form 2026 August 21}

\pubyear{2026}

\begin{document}
\label{firstpage}
\pagerange{\pageref{firstpage}--\pageref{lastpage}}
\maketitle

\begin{abstract}
We revisit archival \textit{Chandra} ACIS-S and \textit{XMM-Newton} EPIC observations of the Centaurus cluster to re-examine the Fe abundance distribution in its cool core and to compare CCD-based measurements with recent XRISM Resolve results. We derive radial abundance profiles using spectral deprojection and multi-phase plasma modelling, and test the sensitivity of the inferred metallicity structure to the adopted deprojection method, atomic database, and assumptions about the temperature structure. Both \textit{Chandra} and \textit{XMM-Newton} recover a strong off-centre Fe abundance peak of about $3\,Z_{\odot}$ at $r \sim 15$~kpc. When the central spectra are modelled with deprojected two-temperature plasma models and current atomic data, the innermost Fe abundance increases to values broadly consistent with the XRISM Resolve measurement, indicating that much of the classical deep central abundance dip is caused by unresolved multi-phase structure and modelling systematics. Nevertheless, a residual central decline remains: the Fe abundance still decreases by approximately a factor of two from the off-centre peak toward the innermost few kpc. Finally, allowing the hot and cool thermal components to have independent Fe abundances suggests a possible multi-metallicity structure in the central few kpc, with a metal-rich hot phase, $Z_{\mathrm{hot}} \approx 1.6 - 1.7\,Z_{\odot}$, and a much lower-abundance cool phase, $Z_{\mathrm{cool}} = 0.52 \pm 0.06\,Z_{\odot}$. These results imply that the remaining abundance drop in Centaurus is likely produced by a combination of true chemical structure and residual spectroscopic biases, such as resonance scattering, rather than by a single modelling effect.
\end{abstract}


\section{Introduction}

Early X-ray observations of galaxy clusters provided the first evidence that the intracluster medium (ICM) is enriched with heavy elements. The initial detections were limited to the iron K-shell emission line, observed in cluster spectra obtained with proportional counters, which demonstrated the presence of Fe in the hot plasma \citep{Mitchell1976, Serlemitsos1977}. Using a sample of nearby galaxy clusters, \citet{Mushotzky1978} showed that the ICM is significantly enriched, with typical iron abundances of about $0.3 - 0.5$ times the Solar metallicity. Subsequent observations with the \textit{Einstein Observatory} led to the detection of emission lines of additional elements, including O, Mg, Si, and S \citep{Canizares1979, Mushotzky1981, Lea1982}, establishing that the ICM contains a broad range of metals synthesised by stellar and supernova activity. High-redshift X-ray observations showed that the mean metal abundance of the ICM exhibits little to no evolution with redshift, indicating that most of the enrichment must have taken place at early epochs \citep{Mushotzky1997, Finoguenov2000}. This early enrichment scenario is further supported by studies of cluster outskirts, which indicate that metals are widely distributed throughout the ICM, with metallicities of $0.2 - 0.3$ Solar observed out to the virial radius \citep{Fujita2008, Urban2017}.

Spatially resolved X-ray studies of cluster cores revealed a pronounced increase in metallicity toward the centres of cool-core systems, where the metal abundance rises monotonically and reaches Solar or even super-Solar values \citep{Fukazawa1994, DeGrandi2001}. Nonetheless, X-ray observations at the turn of the millennium using detectors with high spatial resolution (\textit{Chandra} and \textit{XMM-Newton}) revealed that, for nearby systems such as Abell 2199 \citep{Johnstone2002}, the Centaurus cluster \citep{Sanders2002}, and the Perseus cluster \citep{Schmidt2002, Churazov2003}, the measured metallicity profiles drop back to sub-Solar values when the innermost tens of~kpc are resolved. This central abundance dip is not present in all systems, but has later been observed in a wide variety of them, including giant elliptical galaxies (NGC 4636, \citealp{Mernier2017}), galaxy groups (NGC 5044 and NGC 5813, \citealp{Mernier2017}; HCG62, \citealp{Rafferty2013}), as well as other galaxy clusters (Abell 262 and Abell 1991, \citealp{Panagoulia2015}; Ophiuchus cluster, \citealp{Million2010}). Using a sample of 44 nearby cool-core galaxy clusters, groups, and ellipticals, \cite{Mernier2017} have observed the abundance to drop in the centre for about 30 per cent of the studied systems, while \cite{Liu2019} have detected a central Fe abundance dip for 10 out of 12 studied galaxy groups and clusters.

Several physical mechanisms have been proposed to explain the distribution of metals in the ICM and also their deficiency in cluster cores. Heavy elements are believed to be introduced into the intracluster medium through various channels: galactic winds from star-forming galaxies and supernovae, ram pressure stripping of satellite galaxies as they move through the ICM \citep{Schindler2005, Cui2010}, and AGN-driven outflows that can expel metal-enriched gas from the central galaxy \citep{Sanders2005, Simionescu2008, Simionescu2009}. Once metals are present in the ICM, different processes may contribute to their redistribution and to the observed central abundance depressions. AGN feedback can redistribute metals through powerful jets and outflows, and deposit them at larger distances from the cluster core, potentially creating regions of higher metallicity with respect to the centre and thus producing an observed central metallicity drop \citep{Panagoulia2015, Liu2019}. 

Gravitational sedimentation and diffusion may physically separate heavy elements from lighter ones over cosmic timescales, though these processes operate relatively slowly in dynamically active environments. Observations of central abundance peaks in cool-core clusters showed the necessity for long enrichment times of $\geq 5$~Gyr to build up and maintain steep metal gradients, implying that neither major mergers nor strong convective disruption by AGN bubbles have been frequent enough to fully mix these metals \citep{Bohringer2004}. Additionally, helium sedimentation and thermal diffusion can also be responsible for apparent abundance drops -- enhanced helium abundance in cluster cores leads to overestimated continuum emission and artificially suppressed metal content estimates \citep{Ettori2006}. Increasing the assumed central helium abundance by 50\% can eliminate the observed iron drop in some systems \citep{Mernier2017}. However, recent models suggest that helium-related processes may be less important and that AGN feedback is dominant in shaping abundance profiles, particularly in galaxy groups where most iron drops occur \citep{Panagoulia2015, Mernier2017}. 

Another physically motivated explanation is dust depletion, in which a fraction of heavy elements condenses into dust grains and is removed from the X-ray-emitting phase. In this scenario, reactive elements such as Fe, Si, S, Mg, and Ca are preferentially depleted, while noble elements remain in the gas phase, potentially leading to element-dependent drops in central abundance. Dust-bearing cold filaments and clouds are commonly observed in cool-core cluster centres, often co-spatial with H$\alpha$ emission and infrared dust lanes, suggesting that metals released by the central galaxy can be temporarily hidden from X-ray view before being redistributed by AGN activity \citep{Panagoulia2015, Sanders2016}. Furthermore, the presence of cold, dusty gas in cluster cores can lead to intrinsic soft X-ray absorption, suppressing metal line emission and biasing abundance measurements if not properly accounted for. Such absorption has been inferred in several cool-core systems, including Centaurus \citep{Fabian2022, Fabian2024}.

Observational and systematic effects also play a significant role in the apparent drops in abundance. Projection effects, arising from the superposition of gas with different thermodynamic properties along the line of sight, can bias both the inferred temperatures and metallicities \citep{Sanders2007}. Employing techniques that account for projection effects either using direct spectral deprojection or via spectral modelling, such as \texttt{dsdeproj} \citep{Sanders2007, Russell2008} or \texttt{projct} (Xspec; \citealp{Arnaud1996}) respectively, is therefore crucial for spatially resolved abundance studies and especially important for systems with pronounced temperature gradients such as cool-core clusters. In addition, spectral fitting can be affected by the so-called `Fe-bias', a systematic underestimation of the iron abundance that occurs when an intrinsically multi-temperature plasma emission is modelled with an overly simplified single-temperature model \citep{Buote2000, Werner2008}. It has been demonstrated that this effect can, on average, lower Fe abundance estimates by a factor of $1.5 - 2$ \citep{Buote2000, Su2013}. 

Additionally, the effect of resonance scattering can suppress the observed flux of the strongest (optically thick) resonant lines in dense cluster cores by scattering photons out of the line of sight. If not accounted for in spectral modelling, this effect can lower the inferred central metal abundances and increase the metallicity at larger distances \citep{Gilfanov1987}. The magnitude of the effect depends on the line optical depth and on the velocity broadening (turbulence), and it has been widely explored both as a diagnostic of gas motions and as a potential systematic in core metallicity measurements \citep{Churazov2004, Werner2009, Ogorzalek2017}. Recently, \cite{Stofanova2025} introduced and applied the \textsc{SPEX} \texttt{clus} model \citep{Kaastra2024}, demonstrating that a combination of multi-temperature plasma structure and resonance scattering can, in some cases, reproduce an apparent central Fe abundance drop in less massive and cooler systems. They also concluded that these effects alone are generally insufficient to explain the abundance drops reported in more massive clusters, and that projection can additionally bias the best-fit temperature profiles in such objects.

\subsection{Centaurus cluster}

The Centaurus cluster (Abell\,3526 or NGC\,4696) represents an extreme case of metal enrichment and abundance morphology across known galaxy clusters. Previous X-ray studies revealed a steeply peaked metallicity profile, with Fe abundances rising to highly super-Solar values of $Z \sim 2 \: Z_{\odot}$ at radii of $\sim 15$~kpc, followed by a pronounced drop to sub-Solar levels ($\sim 0.5 \: Z_{\odot}$) within the central $\lesssim 5$~kpc \citep{Sanders2002}. The amplitude of this drop is significantly larger than observed in most other cool-core systems, largely also because the metallicity at intermediate radii is exceptionally high. Subsequent studies confirmed that this central decrease is not limited to iron but is also present for other elements such as Si, S, Ca, and Mg, while noble elements like Ar show a much weaker central decline \citep{Sanders2016, 2019A&A...623A..17L}. This element-dependent behaviour has been interpreted as a possible sign of metal depletion onto dust grains in the densest central regions.

It has also been demonstrated that part of the apparent central abundance drop in Centaurus arises from spectral modelling biases. In particular, \cite{Sanders2016} and \cite{2019A&A...623A..17L} showed that the presence of multi-phase gas in the core leads to a significant Fe-bias when modelling the emission with single-temperature models. When two-temperature or more complex multi-temperature models (e.g., \texttt{gadem}) are adopted, the inferred central Fe abundance increases substantially, reaching values of about $1$ Solar within the inner $\sim 5$~kpc. While a residual drop may still be present, its magnitude is considerably reduced compared to single-temperature deprojected profiles, highlighting the importance of properly accounting for thermal structure in the cluster core.

Recent observations with the XRISM Resolve instrument have provided an independent and high-resolution view of the metal content in the core of the Centaurus cluster. Using Resolve spectra in the $1.7 - 10$ keV band and modelling the central region with a two-temperature plasma, \cite{XRISM2025} measured a super-Solar Fe abundance, $Z_{\text{Fe}} \approx 1.6 \: Z_{\odot}$, significantly higher than previous estimates based on broad-band \textit{Chandra} or \textit{XMM-Newton} analyses. A complementary analysis of \textit{Chandra} data in the same work demonstrated that the low central Fe abundance ($\sim 0.5 \, Z_{\odot}$) is recovered only when fitting the full $0.5 - 7$ keV band with a single-temperature model, whereas restricting the fit to the hard band ($1.7 - 7$ keV), better corresponding to the energy range of XRISM Resolve, yields a much higher central abundance, consistent with the XRISM results.

Beyond iron, XRISM has enabled precise measurements of abundance ratios for a wide range of elements in the Centaurus core. Using Resolve data, \cite{Mernier2026} measured Si/Fe, S/Fe, Ar/Fe, Ca/Fe, Ni/Fe and other ratios, finding that the majority are consistent with Solar values within uncertainties. Similar conclusions are reached by Fukushima et al. (in prep.), who report that the spatial distributions of Si, S, Ar, Ca, and Ni broadly track that of Fe and show no strong differential trends in the hot ICM. These results indicate that, at least for the volume-filling hot phase, the chemical composition of the Centaurus core is close to Solar, with no strong evidence for element-selective depletion in the gas phase itself.

The Centaurus cluster also hosts multiple generations of AGN-driven X-ray cavities, indicative of repeated feedback episodes. \cite{Sanders2016} identified up to three distinct generations of cavities in deep \textit{Chandra} data within the central 10~kpc. The detection of three separate cavity generations was later reinforced by \cite{XRISM2025}, who used an image segmentation tool, CADET \citep{Plsek2024}, to detect the cavities in broad-band \textit{Chandra} images. Despite this prolonged AGN activity, XRISM Resolve observations reveal only modest levels of turbulence in the core, with velocity dispersions of order $\sim 60-120$ km s$^{-1}$ \citep{XRISM2025}. Such low turbulence implies that resonance scattering effects may not be substantially suppressed. Modelling by \cite{Kondo2026} shows that for turbulence levels of $\sim 100$ km s$^{-1}$, the optical depth of the Fe XXV He$\alpha$ line reaches $\tau \sim 0.7$ within $\sim 10$~kpc, leading to a suppression of the line flux by $\sim 20\%$. Resonance scattering may therefore contribute, alongside multi-temperature structure and dust depletion, to the apparent central abundance drops inferred from CCD-resolution spectra.

This paper is organised as follows. In Section 2, we explain the data reduction and spectral extraction process for both \textit{Chandra} and \textit{XMM-Newton} data. Section 3 describes the spectral modelling with emphasis on the deprojection approach. In Section 4, we present the temperature and Fe abundance radial profiles. In the Discussion section, we compare the central abundances obtained with different methods and detectors, and discuss possible origins of the remaining central metallicity drop.

\begin{figure}
    \centering
    \includegraphics[width=\columnwidth]{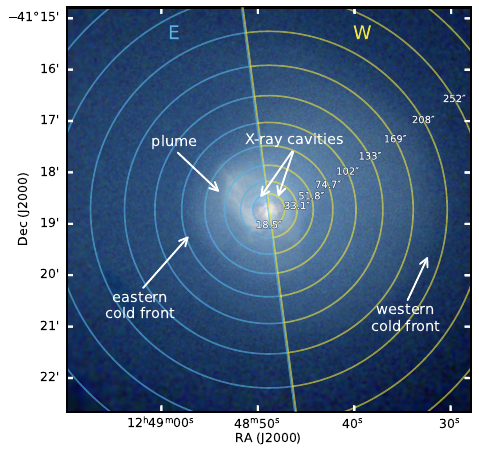}
    \caption{False-colour \textit{Chandra} image of the Centaurus cluster with marked position of the western and eastern cold fronts, the plume, and the central X-ray cavities. Visualised are also the eastern (E) and western (W) semicircles corresponding to the radial bins used for side-resolved spectral extraction, labelled with their outer radii.}
    \label{fig:rgb_image}
\end{figure}

\section{Data processing}

\subsection{Chandra X-ray Observatory}

For this study of abundance morphology in the Centaurus cluster's ICM, we have revisited 12 archival non-grating \textit{Chandra} observations with the ACIS-S3 chip aimed at the central galaxy NGC\,4696, with a total cleaned exposure time of 698.0~ks (see Table \ref{tab:ngc4696_exposures}). All \textit{Chandra} observations were processed using the latest CIAO 4.18 pipeline \citep{Fruscione2006} and current calibration files (CalDB 4.12.3). The point sources were detected using the \texttt{wavdetect} script on the merged $0.5 - 7.0$~keV image (scales of 2, 4, and 8 pixels, $\texttt{sigthresh} = 10^{-5}$, $\texttt{ellsigma} = 3.5$), visually inspected, and omitted from further analysis. The background light curves were extracted in the $0.5 - 7.0$~keV band and used to deflare the observations using the \texttt{deflare} routine. Blank-sky background event files were obtained using the \texttt{blanksky} script.

For the spatially resolved deprojected spectral analysis, we produced spectra from 13 concentric annuli centred at the X-ray surface brightness peak, with the outermost annulus of 500 arcsec ($\approx 91.5$~kpc). To match the extent of the ACIS-S chip, spectra for annuli 10, 11, 12, and 13 were extracted from circular sectors with widths of 115$^{\circ}$, 90$^{\circ}$, 70$^{\circ}$, and 60$^{\circ}$ on each side\footnote{Corresponding angular sizes for these partial annuli were written into spectral headers as \textit{angleNl} and \textit{angleNu} keywords for \texttt{projct} and \textit{XFLT0004} and \textit{XFLT0005} keywords for the \texttt{dsdeproj} deprojection tools.} and varying rotational angle to match the roll angle of each observation. All spectra were extracted using the \texttt{specextract} command and binned using \texttt{ftgrouppha} \citep{Kaastra2016} to at least one count per bin. Background spectra were extracted from blanksky background files and, during spectral modelling, treated using the \texttt{wstat} statistic (modified \texttt{cstat}; \citealp{Cash1979}). The radii of all annuli are listed in Table~\ref{tab:annuli}. The outermost annulus is used only for the deprojection and is not shown in the radial profiles.

To also compare the abundance profiles in various directions, the spectra were further extracted from semicircles in the eastern ($100^{\circ}-280^{\circ}$) and western ($280^{\circ}-100^{\circ}$) directions (see Figure \ref{fig:rgb_image}), corresponding to the eastern and western cold fronts. Our further motivation for splitting the extraction annuli into two semicircles was the fact that the contribution of the cold-phase gas is presumably higher in the eastern direction due to the presence of a red-ish plume substructure.

\subsection{XMM-Newton}

To assess the reliability of the radial trends derived from the \textit{Chandra} data, we also analysed \textit{XMM-Newton} observations of the Centaurus cluster. We restricted the analysis to ObsID 0406200101 (124~ks), which provides the longest exposure with NGC\,4696 at the aim point. Spectra were extracted from the EPIC MOS1, MOS2, and pn detectors in the same annuli as adopted for the \textit{Chandra} analysis, enabling a direct comparison between the two data sets. Unlike for \textit{Chandra}, the outer annuli were not restricted to sectors (Table~\ref{tab:annuli}).

The EPIC event files were processed using SAS v21.0 following the standard reduction procedure. Soft-proton flares were filtered using the \texttt{espfilt} task with $2\sigma$ clipping of the $10 - 12$~keV and $0.3 - 10$~keV light curves \citep{DeLuca2004, Snowden2008}. Point sources were detected independently in the EPIC data using the \texttt{edetect\_chain} task and excised with circles of 10~arcsec radius. For the spectral analysis, single to quadruple events were retained for MOS and single-pixel events for pn, and response files were generated for each detector and extraction region. Background spectra were extracted from blank-sky files using detector regions identical to the source annuli. The resulting spectra were used to derive deprojected radial profiles using the same spectral modelling approach as used for \textit{Chandra} data and to verify the consistency of the results obtained from \textit{Chandra} observations.

\section{Spectral modelling}
\label{section:spectral_fitting}

The spectra from each annulus were fitted with a single-temperature or two-temperature \texttt{vapec} model\footnote{We note that we also tested using a multi-temperature model that assumes a broader distribution of emission measure across temperatures, such as \texttt{gadem} or \texttt{wdem}, but those fits did not provide better statistics than the two-temperature vapec model.}. In addition to the thermal emission, we have included a \texttt{powerlaw} model component with a photon index of 1.9 \citep{Gilli2007} to describe the emission of the central AGN in the innermost annulus, and with a photon index of $\Gamma = 1.56$ \citep{Irwin2003} in outer annuli to account for unresolved point sources from the host galaxy (LMXBs, CVs, CABs). We note, however, that the powerlaw component was only significant for five innermost annuli up to the radius of $\approx 20$~kpc and omitting this component only had a minor effect on the obtained abundance profiles. The Galactic absorption was modelled using the \texttt{phabs} component assuming the \textit{bcmc} cross-section \citep{Bcmc1992}.

To account for projection effects, especially strong in the case of the Centaurus cluster due to its steep temperature gradient, we performed a spectral deprojection by fitting the spectra from individual annuli simultaneously using the \texttt{projct} mixing model component. We note that only one of the thermal components (\texttt{vapec$_{\text{hot}}$}) was multiplied by the \texttt{projct} model, assuming that only the hot component is volume-filling and should thus be deprojected. The cold thermal component (\texttt{vapec$_{\text{cold}}$}) was included to describe the colder plasma associated with the plume-like feature (Figure \ref{fig:rgb_image}), which has a complex non-symmetric structure, is dominant only in the centre of the system, and is assumed to have a nearly constant temperature of $\approx 0.8$~keV. In the case of a two-temperature model, the full model expression for each annulus is defined as follows:
\begin{center}
    \texttt{projct(phabs(vapec$_{\texttt{hot}}$))+phabs(vapec$_{\texttt{cold}}$ + powerlaw).}
\end{center} \vspace{2mm}
For comparison, we also performed a direct spectral deprojection using the \texttt{dsdeproj} tool \citep{Sanders2007, Russell2008}. 

The temperatures and Fe abundances of individual annuli were allowed to vary. However, in order to constrain these parameters with a relative uncertainty smaller than 20 per cent, for some of the neighbouring annuli, we tied together the temperatures and abundances for two or more neighbouring annuli (e.g., in annuli 1 and 2, the temperatures were allowed to vary independently, but abundances were tied together). Emission lines of the following elements Mg, Si, S, Ar, and Ca were identified, and abundances of these elements were untied from that of Fe, but remained tied across neighbouring annuli in the same manner as Fe. During the fitting procedure, model parameters were thawed gradually to improve convergence. We first fitted the normalisations of the apec and then the powerlaw components, followed by temperatures of apec components, their Fe abundances, and finally the abundances of the remaining elements.

Spectral fitting of the \textit{Chandra} data was performed in the $0.7 - 7.0$~keV band and also in the full broad \textit{Chandra} ACIS-S energy band of $0.5 - 7.0$~keV. For comparison with XRISM Resolve estimates, we have also performed single-temperature fits in the hard X-ray band matching the lower energy limit of the XRISM Resolve detector ($1.7-7.0\:$keV). For the \textit{XMM-Newton} data, we used the $0.5 - 7.0$~keV band for the EPIC MOS spectra and the $0.7 - 7.0$~keV band for the EPIC pn spectra.

The spectral modelling was performed using \textit{PyXspec} 2.1.4 package (\textit{Xspec} 12.14.1; \citealp{Arnaud1996}). During the fitting, the redshift was fixed to $z = 0.0104$ \citep{Lucey1986}, and the galactic hydrogen column of both \texttt{phabs} components was fixed to the value of $N_H=1.22\times 10^{21}\rm\: cm^{-2}$ \citep{2013MNRAS.431..394W}. All the abundances are expressed with respect to proto-Solar values reported by \cite{Lodders2009}. We assumed the standard flat $\Lambda$CDM cosmology, with $H_0 = 70$\:km s$^{-1}$ Mpc$^{-1}$, $\Omega_{\mathrm{m},0} = 0.27$, and $\Omega_{\Lambda,0} = 0.73$. The uncertainties are expressed as 1$\sigma$ credible intervals and were estimated from posterior distributions obtained via MCMC simulations using the Goodman-Weare algorithm \citep{Goodman2010}. To compare the spectral fits obtained with the latest AtomDB version used here (AtomDB 3.1.3; \citealp{Foster2012}) with previous versions as well as different atomic databases, we also repeated the fits using AtomDB v3.0.9 and \textsc{SPEXACT} v3.08.01, an atomic database used in \textsc{SPEX} spectral fitting package \citep{spex, Kaastra2024}.

\section{Results}
\label{section:results_centaurus}

\begin{figure}
    \centering
    \includegraphics[width=\linewidth]{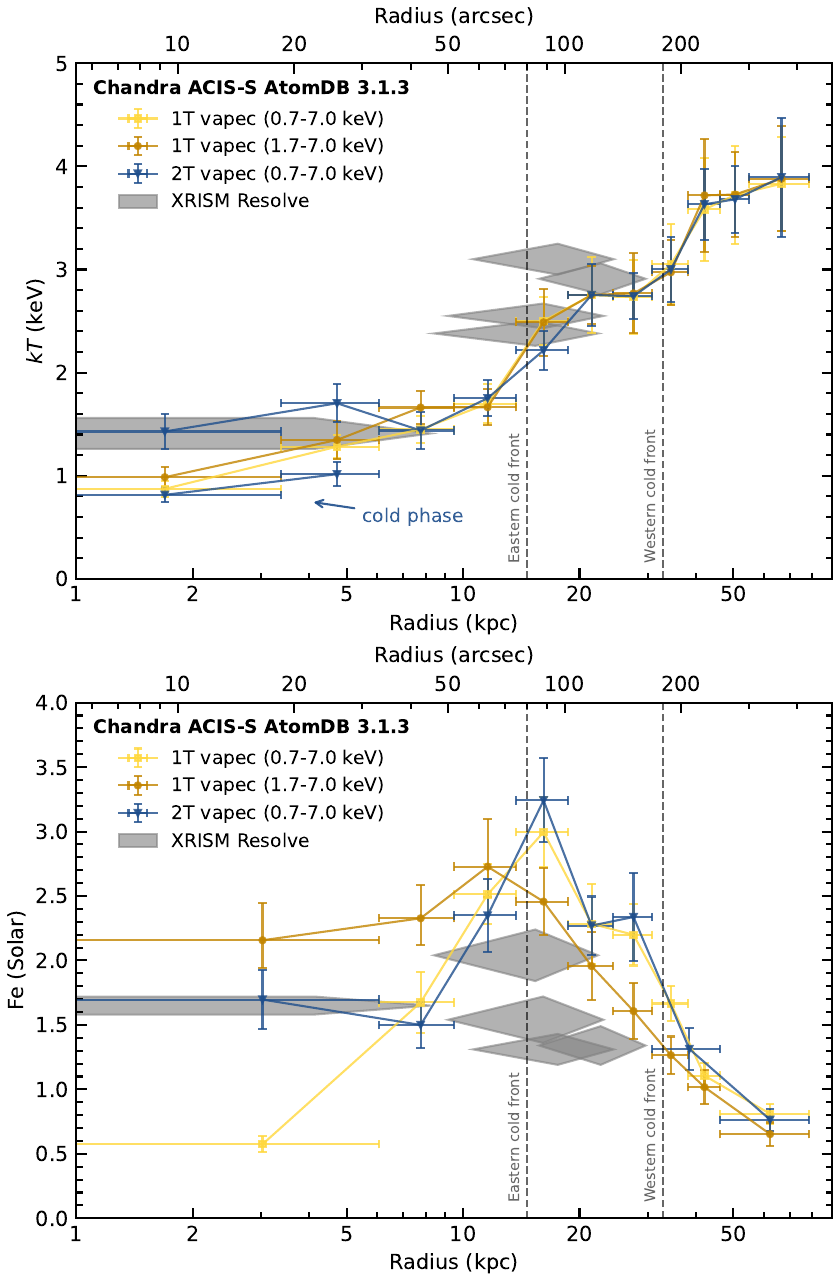}
    \caption{Temperature (\textit{upper}) and iron (Fe) abundance (\textit{lower}) deprojected radial profiles obtained from \textit{Chandra} data using a single-temperature \texttt{vapec} model fitted in the broad $0.7 - 7.0$ keV band, a single-temperature model fitted in the hard $1.7 - 7.0$ keV band, and a two-temperature \texttt{vapec} model fitted in the broad band. Grey shaded regions show the projected XRISM Resolve measurements \citep{XRISM2025}. Vertical dashed lines mark the positions of the eastern and western cold fronts. In the two-temperature fit, the low-temperature points in the innermost bins correspond to the cold phase.}
    \label{fig:1T_vs_2T_vs_hard}
\end{figure}

We first compare the deprojected \textit{Chandra} profiles obtained with three different spectral configurations: a single-temperature fit and a two-temperature fit in the $0.7 - 7.0$ keV energy band, and a single-temperature fit in the hard $1.7 - 7.0$ keV band, matching the lower energy limit of the XRISM Resolve detector. The resulting temperature and Fe abundance profiles are shown in Figure \ref{fig:1T_vs_2T_vs_hard}, together with the XRISM Resolve measurements \citep{XRISM2025} which provide projected profiles of studied quantities.

The upper panel of Figure \ref{fig:1T_vs_2T_vs_hard} shows that all three approaches recover the same overall temperature structure. From the outermost annulus toward the centre, the temperature decreases from nearly $4$ keV to about $1$ keV in the central few~kpc. The main differences are limited to the innermost region. The broad-band and hard-band single-temperature fits provide very similar temperature profiles, while the two-temperature model resolves a separate cool phase ($\approx 0.8$ keV) in the innermost two radial bins, in addition to the hotter volume-filling component ($\approx 1.4 - 1.6\:$keV).

The Fe profiles in the lower panel show the same general radial trend for all three models: the abundance rises inward from sub-Solar values at large radii, reaches a strong maximum of about $3 \: Z_{\odot}$ at $r \sim 15$~kpc, and then decreases again toward the centre. The main difference between the models is in the depth of this central drop, with the hard-band fit having the Fe peak shifted slightly closer to the centre. The broad-band single-temperature fit gives the strongest drop, with the innermost Fe abundance falling to about $0.6 \: Z_{\odot}$. The hard-band single-temperature fit yields higher central values, around $2.1 \: Z_{\odot}$, while the two-temperature fit gives an intermediate central abundance of about $1.7 \: Z_{\odot}$. Notably, the hard-band single-temperature fit yields a higher central Fe abundance than the broad-band two-temperature fit. The origin of this difference is not immediately clear. It shows that the inferred central Fe abundance remains sensitive to both the selected energy range and the adopted spectral description, even when a second thermal component is included.

These central Fe abundances of the two-temperature model are broadly consistent with the XRISM Resolve measurements \citep{XRISM2025}. Nevertheless, the abundance peak at $r \sim 15$~kpc is substantially stronger in the \textit{Chandra} profiles than in the XRISM data, where it reaches only about $2 \: Z_{\odot}$. We note, however, that the metallicity derived from the XRISM Resolve data may also be affected by projection effects, as the analysis of \citet{XRISM2025} accounted only for spatial spectral mixing (SSM) and did not correct for projection.

\subsection{Comparison to \textit{XMM-Newton}}

To test whether the Fe profile derived from the \textit{Chandra} ACIS-S data could be affected by instrument-specific systematics, we repeated the same two-temperature deprojected analysis using \textit{XMM-Newton} EPIC data. The fitting setup was kept as similar as possible to the \textit{Chandra} case, including the energy band and the tying of temperatures and abundances across neighbouring annuli. We used all three EPIC detectors, MOS1, MOS2, and pn. Since the MOS1 and MOS2 profiles were consistent within uncertainties, their profiles were averaged into a single MOS profile.

\begin{figure}
    \centering
    \includegraphics[width=\linewidth]{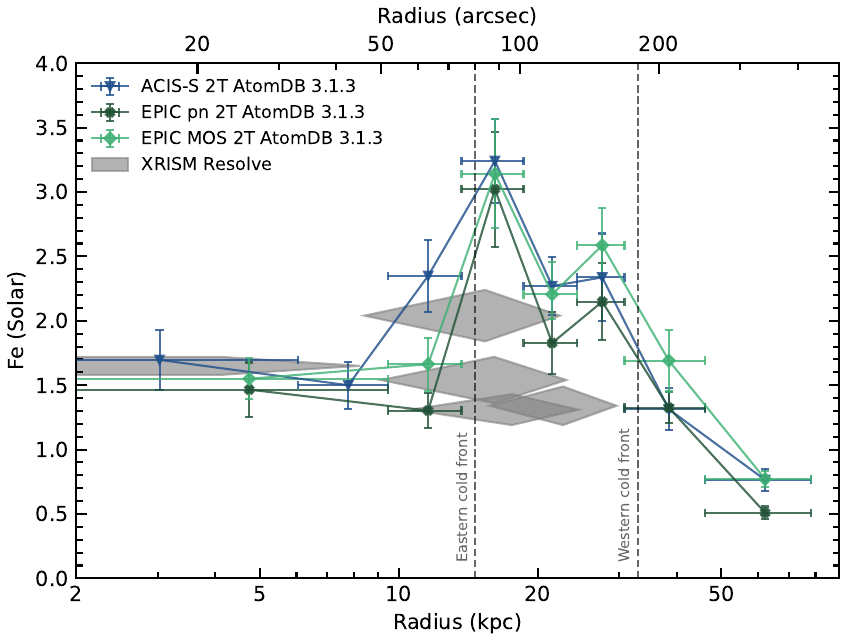}
    \caption{Comparison of deprojected Fe abundance profiles obtained with the two-temperature model from \textit{Chandra} ACIS-S and \textit{XMM-Newton} EPIC MOS and pn data. Grey shaded regions show the projected XRISM Resolve measurements \citep{XRISM2025}.}
    \label{fig:chandra_vs_xmm}
\end{figure}

Figure \ref{fig:chandra_vs_xmm} shows that \textit{XMM-Newton} data recover the same main Fe abundance pattern as the \textit{Chandra} \hbox{ACIS-S} data. In all instruments, the Fe abundance increases inward from the outskirts, reaches a clear maximum of about $3 \: Z_{\odot}$ in the fifth annulus ($\sim 15$~kpc), and then decreases again in the central bins. The central Fe abundances are also broadly comparable within uncertainties, although the EPIC pn values are slightly lower than those from EPIC MOS and also \textit{Chandra} ACIS-S. At intermediate radii, the EPIC MOS profile remains higher, while pn is consistently lower than MOS. Despite these small offsets, the overall agreement is good and supports the view that the strong Fe peak at $\sim 15$~kpc is not specific just to \textit{Chandra} data.

Due to the broader point spread function of \textit{XMM-Newton} (half-energy width of $\approx 15$~arcsec), comparable to the width of the innermost annuli, the EPIC profiles are partly smoothed by mixing of emission between neighbouring annuli, which we did not correct for. This can reduce the contrast between the central drop and the off-centre peak, but both features are still clearly visible in the EPIC data.

We also compared the radial profiles of the other fitted elements, namely Mg, Si, S, Ar, and Ca, shown in Figure \ref{fig:profile_elements}. The Si and S profiles are broadly consistent between \textit{Chandra} and \textit{XMM-Newton}, while Ar and Ca have large uncertainties but remain comparable within those errors. The clearest differences are seen for Mg, where both EPIC MOS and pn profiles do not show as pronounced a metallicity peak at $r \sim 15$~kpc as the \textit{Chandra} data.

The central spectra from the individual instruments, shown in Figure \ref{fig:spectra}, indicate that the temperatures of the hot and cold components and their relative normalisations are comparable across \textit{Chandra} (the AtomDB 3.1.3 version), EPIC MOS, and EPIC pn. The main difference is that the powerlaw component in the EPIC pn fit is weaker than in \textit{Chandra} and MOS. However, removing the powerlaw component had little effect on the derived central Fe abundance and, when it does affect the fit, it increases the central Fe value. We therefore suggest that the lower EPIC pn abundances are unlikely to be caused mainly by the treatment of the hard continuum.

\subsection{Eastern vs Western cold front}

\begin{figure}
    \centering
    \includegraphics[width=\linewidth]{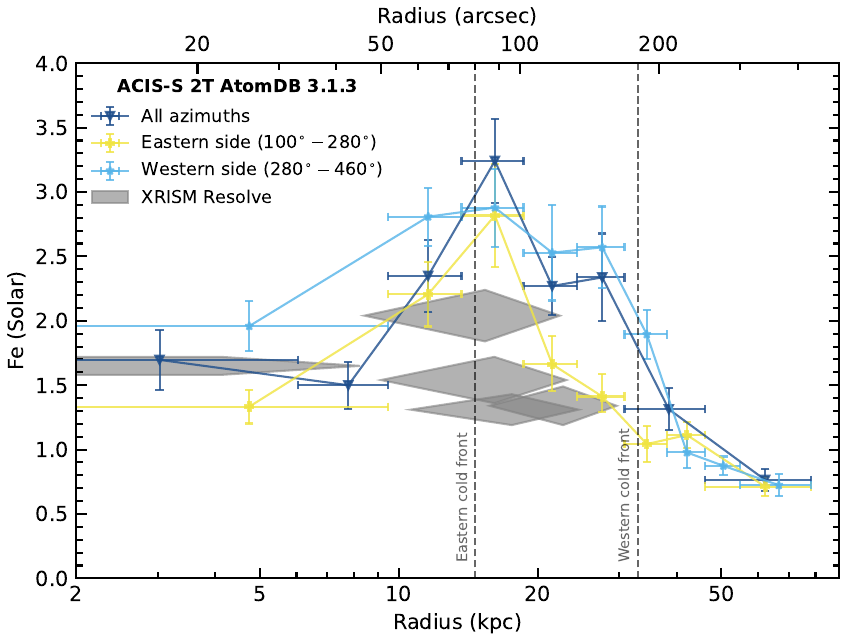}
    \caption{Comparison of deprojected Fe abundance profiles obtained from azimuthally averaged \textit{Chandra} data (Chandra 2T) and from the eastern (Chandra 2T East) and western (Chandra 2T West) semicircles, all fitted with the two-temperature model. Grey shaded regions show the projected XRISM Resolve measurements \citep{XRISM2025}.}
    \label{fig:west_vs_east}
\end{figure}

Because the core of the Centaurus cluster is clearly asymmetric, we also extracted spectra separately from the eastern and western semicircles shown in Figure \ref{fig:rgb_image}. Both sides were fitted with the same two-temperature model. The resulting Fe abundance profiles are shown in Figure \ref{fig:west_vs_east}.

Both sides exhibit behaviour similar to the azimuthally averaged profile. In both directions, the Fe abundance rises from lower values at large radii to a pronounced peak at $r \sim 15$~kpc, and then decreases again toward the centre. The peak value is very similar on both sides, reaching about $2.8 - 2.9\,Z_{\odot}$, while the azimuthally averaged profile is slightly above $3 \, Z_{\odot}$ in that radial bin.

The main difference is in the shape of the profile around the peak. On the western side, the high-abundance region is broader and remains elevated out to nearly $30$~kpc, with Fe still around $2.5-2.6\:Z_{\odot}$ in the bins just outside the peak. On the eastern side, the profile declines more rapidly outside the peak and falls to about $1.7\:Z_{\odot}$ shortly beyond $\sim 20$~kpc. In the centre, the western profile is higher than the eastern one, possibly due to the accumulation of systematic effects, although the values nearly overlap within uncertainties.

The two sides also differ in the extent of the cool component ($\approx 0.8 - 0.9$ keV). On the eastern side, where the plume-like soft structure is present, the cool thermal component can be constrained in the inner two annuli ($\lesssim 6$ kpc), while on the western side, it can only be constrained in the innermost annulus ($\lesssim 3.4$ kpc).

\section{Discussion}

Using a deprojected two-temperature model with the latest AtomDB atomic data (AtomDB 3.1.3), we find central Fe abundances that are broadly consistent, within uncertainties, with the projected XRISM Resolve measurements \citep{XRISM2025}. Compared with earlier CCD studies, this likely reflects a combination of factors rather than a single change: a better description of the multi-phase gas together with a well-resolved central temperature gradient, a new version of atomic data, and the use of a \texttt{projct}-based deprojection. In this sense, the present results support the idea that a substantial part of the very deep central dip reported in earlier analyses was related to the difficulty of modelling the complex core with CCD spectra \citep{Sanders2016, 2019A&A...623A..17L, XRISM2025}.

At the same time, the abundance drop is not removed completely. In the azimuthally averaged two-temperature profile, the Fe abundance still decreases from the strong peak at $r \sim 15$~kpc toward the innermost few~kpc by a factor of $\sim 2$. The same general behaviour is also seen in the eastern and western sector profiles, although the detailed radial shape differs between the two sides. After reducing the Fe-bias, a smaller residual central drop therefore remains.

The present results shift the emphasis from whether the whole drop can be produced by overly simple spectral modelling to how much of the remaining decrease in Fe abundance between the off-centre peak and the cluster centre is physical and how much is due to residual modelling uncertainties. In this respect, our results are broadly consistent with earlier work showing that multi-temperature modelling weakens the drop substantially, even if it does not remove it completely \citep{Sanders2016,2019A&A...623A..17L}.

\subsection{Residual fitting biases}

\begin{figure}
    \centering
    \includegraphics[width=\linewidth]{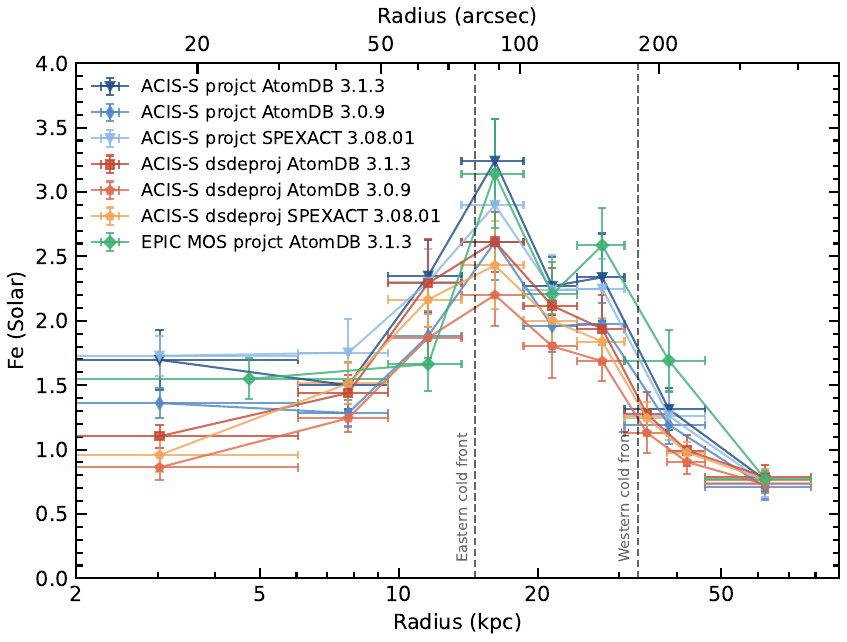}
    \caption{Comparison of deprojected two-temperature Fe abundance profiles illustrating the sensitivity of the estimated absolute values to the adopted analysis method and plasma code. Shown are \textit{Chandra} ACIS-S profiles obtained with \texttt{projct} and \texttt{dsdeproj} using AtomDB v3.1.3, AtomDB v3.0.9, and \textsc{SPEXACT} v3.08.01, together with the \textit{XMM-Newton} EPIC MOS \texttt{projct} profile based on AtomDB v3.1.3.}
    \label{fig:fe_methods}
\end{figure}

The remaining central abundance estimates still depend noticeably on the adopted atomic database, deprojection method, and, to a lesser extent, on details of the spectral fitting setup. This is illustrated in Figure \ref{fig:fe_methods}, which compares Fe profiles obtained using different deprojection approaches and atomic databases, together with the \textit{XMM-Newton} MOS result. All profiles exhibit the same broad behaviour: a pronounced Fe peak at $r \sim 15$~kpc and a central drop to about half that value. However, the absolute Fe abundance in the innermost bins varies significantly, especially between \texttt{projct} and \texttt{dsdeproj}, and to a lesser extent between individual versions of AtomDB and \textsc{SPEXACT} (see Figures \ref{fig:fe_methods} and \ref{fig:corner_all}).

Furthermore, we tested the sensitivity of the Fe profile to the lower-energy limit and to possible additional central absorption (Figure \ref{fig:band_nH}). Extending the fitted energy range from $0.7 - 7.0$~keV to $0.5 - 7.0$~keV, while allowing the O abundance to vary independently from Fe, produces a very similar radial Fe profile. The main difference is a slightly lower Fe abundance at the off-centre peak at $r \sim 15$~kpc. Allowing an additional intrinsic absorption component with free central $N_{\mathrm{H}}$ does not substantially change the recovered profile. These tests show that neither the inclusion of the softest part of the \textit{Chandra} band nor possible excess central absorption is the main driver of the residual central Fe decrease.

We also tested whether an additional cooler gas phase could bias the central abundances. \textit{XMM-Newton} RGS spectra show gas down to $\approx 0.4$~keV in the core of the Centaurus cluster \citep{Sanders2008, Pinto2016}, about half the temperature of our cool component. We therefore added a third component with a fixed temperature of 0.4~keV to the two innermost annuli, with abundances tied to the cool component. With a free normalisation, it is only required in the innermost annulus, with about 14 per cent of the emission measure of the cool component, similar to the RGS estimate of \citet{Sanders2008}. The central Fe abundance then increases slightly to $1.82 \pm 0.08\,Z_{\odot}$, while the rest of the profile remains unchanged. Fixing the normalisation at 10 or 30 per cent changes the central Fe abundance by at most $\approx 10$ per cent, and with independent abundances of both phases (Section \ref{section:multimetal}), the cool phase remains clearly sub-Solar ($0.50 \pm 0.03\,Z_{\odot}$). An additional cooler gas phase therefore does not remove the central Fe drop.

Additional uncertainty is introduced by the deprojection itself. The inner $\sim 30$~kpc of the Centaurus cluster are strongly asymmetric, and in a \texttt{projct}-based fit, where all annuli are linked simultaneously, small mismatches in the assumed geometry or in the projected emission from outer shells can propagate inward and accumulate in the central bins. The sector-resolved profiles provide a similar indication, with the innermost Fe abundances in the eastern and western sectors not being identical, although their uncertainties nearly overlap. Part of this difference may be physical, but it also suggests that residual systematic effects become increasingly important toward the centre. The exact Fe abundance in the innermost bin should therefore be regarded as less secure than the existence and radial position of the strong peak at $r \sim 15$~kpc.

By contrast, the treatment of the hard continuum appears to be less important. Varying or removing the central powerlaw component has only a minor effect on the fitted central Fe abundance, and when a difference is seen, it tends to increase the central Fe value rather than decrease it. The residual drop is therefore unlikely to be driven mainly by contamination from the central AGN or unresolved hard point sources (LMXBs, CVs, CABs, background AGN).

\subsection{Effect of resonance scattering}

Resonance scattering is another effect that may contribute to the observed residual central Fe drop. In the dense cluster core, photons in the strongest resonance lines can be scattered out of the central line of sight and redistributed to larger projected radii. If this process is not included in the spectral model, the reduced line flux in the centre may be interpreted as a lower Fe abundance. The importance of resonance scattering depends on the velocity broadening of the gas, since turbulence reduces the line optical depth. XRISM measured a relatively low turbulent velocity in the Centaurus core of $\lesssim 120$~km\,s$^{-1}$ \citep{XRISM2025} implying that resonance scattering in the strongest Fe transitions may not be fully suppressed. It could therefore modestly deepen the apparent central abundance decrease while also enhancing the Fe peak at larger radii.

We estimated the magnitude of this effect using mock spectra generated with the \texttt{clus} model \citep{Stofanova2025} in the \textsc{SPEX} spectral-fitting package \citep{Kaastra2024}, assuming an exposure time of $\sim 700$ ks. The mock spectra were extracted in identical annuli as used in the main analysis and were fitted with the same deprojection procedure described in Section \ref{section:spectral_fitting} by using the SPEXACT 3.08.01 database. For simplicity, these simulations include only the volume-filling gas component. We therefore adopted a single-temperature radial profile both for generating and fitting the spectra, without including the cooler component associated with the plume-like structure. The fiducial velocity broadening was fixed to $120$~km\,s$^{-1}$.

\begin{figure}
    \centering
    \includegraphics[width=\linewidth]{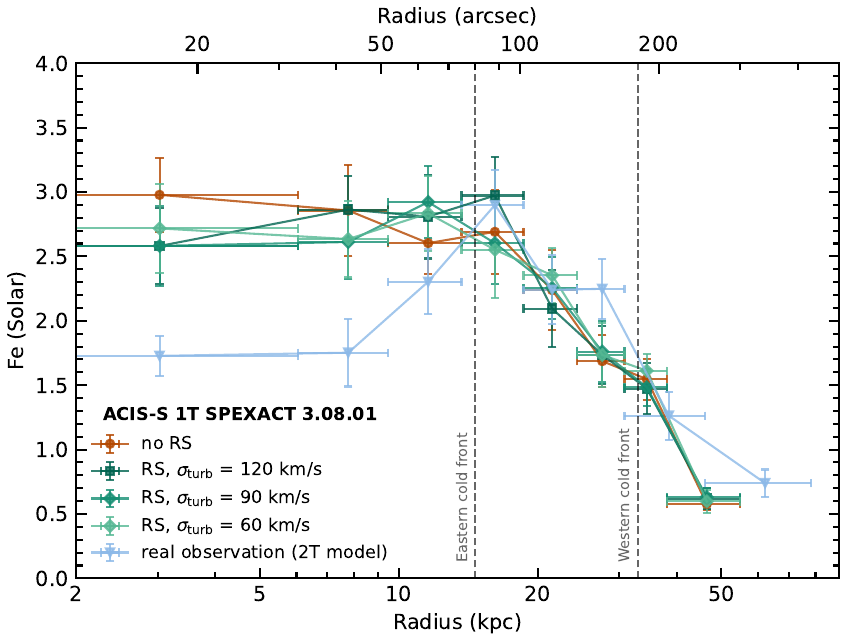}
    \caption{Comparison of deprojected Fe abundance profiles recovered from mock spectra generated with the \texttt{clus} model in \textsc{SPEX} \citep{Kaastra2024}, both with and without the effect of resonance scattering (RS) turned on, with the measured \textit{Chandra} ACIS-S 2T profile. The mock spectra assume a single, volume-filling gas component with an intrinsically flat central Fe abundance profile and a velocity broadening of $120$~km\,s$^{-1}$. Both sets of spectra were fitted using the same deprojection procedure as in the main analysis. Resonance scattering produces a modest decrease in the recovered central Fe abundance and a corresponding enhancement at radii near $15$~kpc.}
    \label{fig:RS}
\end{figure}

To isolate the effect of resonance scattering, we assumed an intrinsically flat Fe abundance profile with a central value of approximately $3\,Z_{\odot}$ within the innermost $\lesssim 15$~kpc. This represents a limiting case in which no intrinsic central Fe drop is present. We then compared the recovered abundance profiles from simulations with and without resonance scattering, as shown in Figure \ref{fig:RS}.

Resonance scattering produces the expected qualitative behaviour. The recovered Fe abundance decreases slightly in the central region, while it increases at radii near the off-centre peak as photons scattered out of the central line of sight are redistributed to larger projected radii. For the fiducial velocity broadening of $120$~km\,s$^{-1}$, the effect corresponds to a decrease of approximately $13\%$ within the central $\sim 5$~kpc and an increase of approximately $11\%$ at $r \sim 15$~kpc.

We also repeated the simulations for lower velocity broadening values of $90$ and $60$~km\,s$^{-1}$. These cases show the same qualitative behaviour, with a modest decrease of the recovered central Fe abundance and a corresponding enhancement near $15$~kpc. The effect is comparable for all values of the velocity broadening and remains small compared with the observed factor of $\sim 2$ difference between the central Fe abundance and the off-centre peak. The recovered profiles are therefore relatively similar over the range of low velocity values considered here. At the spectral resolution of \textit{Chandra} ACIS-S, the data are consequently not very sensitive to resonance scattering and cannot provide a useful constraint on the velocity broadening in the Centaurus core.

The magnitude of the effect is clearly too small to explain the observed factor of $\sim 2$ decrease between the off-centre Fe peak and the centre, consistent with the conclusions of \citet{Sanders2006}, who showed that resonance scattering changes Fe abundances derived from CCD-resolution spectra by approximately $10\%$. Nevertheless, we have shown that resonance scattering can still modestly enhance the apparent central drop and should be considered as an additional systematic effect when interpreting the innermost abundance measurements. However, we note that the present estimate is rather simplified as it does not include the asymmetric cool component or the full multi-temperature structure of the core.

\subsection{Possible origin of the central Fe drop}

The location of the Fe peak is particularly suggestive, as it lies within the region where several generations of X-ray cavities have been reported, consistent with AGN-driven uplift playing an important role in shaping the metal distribution in the inner core \citep{Sanders2016, XRISM2025}. In such a picture, part of the enriched gas released by the central galaxy may have been displaced from the nucleus to radii of $\sim 15$~kpc, producing the observed off-centre maximum.

The east-west differences further suggest that this redistribution is not spherically symmetric. On the eastern side, the Fe abundance declines more rapidly outside the peak, whereas on the western side, the metal-rich region remains broader inside $\sim 30$~kpc. At the same time, the eastern side is accompanied by a stronger cool component associated with the plume-like soft structure. This pattern is consistent with gas sloshing redistributing centrally enriched gas outward, which may help explain why the western profile remains at higher Fe abundance out to larger radii. In this view, the observed behaviour also fits the known asymmetry of the Centaurus core, where the plume, the cold fronts, and repeated AGN activity all affect the thermodynamic structure \citep{Sanders2016}.

Dust depletion may also contribute to this intrinsic central decrease in metal abundance. The core of NGC\,4696 contains dusty optical filaments \citep{Crawford2005}, and previous element-by-element studies of Centaurus have shown that reactive elements such as Fe, Si, and S exhibit stronger central drops than noble elements \citep{Panagoulia2015,2019A&A...623A..17L}, which has been interpreted as evidence that a fraction of the metals may be removed from the X-ray-emitting phase and incorporated into cold, dust-bearing gas. Recent XRISM observations, however, find no spatial variation in the Ar/Fe ratio in the central ICM, providing no evidence for the differential depletion of Fe relative to Ar (Fukushima et al. in prep.). We likewise find no significant radial variation in Ar/Fe, although the uncertainties in our measurements (Figure \ref{fig:profile_elements}) are substantially larger.

\subsection{The multi-metallicity picture}
\label{section:multimetal}

Previous analyses of the Centaurus core have highlighted that the central cool component may affect the inferred metallicity of the hot ICM. The spatially resolved \textit{Chandra} analysis of \cite{Anwesh2025} and \cite{XRISM2025} showed that the inferred central abundance depends strongly on the selected energy band, with higher abundances obtained in the harder band of $2 - 8$~keV or $1.7 - 7$~keV, respectively. This is consistent with the possibility of multiple metallicity phases discussed by \cite{Mernier2026} based on the XMM-Newton RGS estimates. 

\begin{figure}
    \centering
    \includegraphics[width=\linewidth]{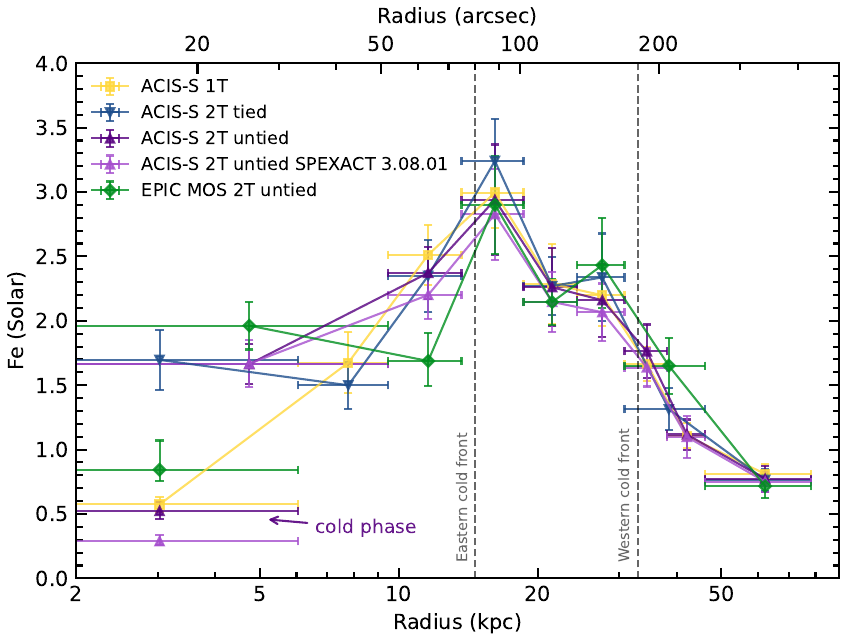}
    \caption{Comparison of deprojected Fe abundance profiles obtained from \textit{Chandra} data using a broad-band single-temperature model (shown for reference), a two-temperature model with the Fe abundances tied between the hot and cool components, and a two-temperature model with the Fe abundances allowed to vary independently. In the untied case, the low inner green point marked by the arrow corresponds to the cool component, whereas the remaining green points show the hot phase. Grey shaded regions show the projected XRISM Resolve measurements \citep{XRISM2025}. Vertical dashed lines mark the positions of the eastern and western cold fronts.}
    \label{fig:1T_2T_untied}
\end{figure}

To examine whether the hot, volume-filling ICM gas and the central cool phase corresponding to the plume-like structure can indeed have different Fe abundances, we repeated the broad-band two-temperature fit, allowing the Fe abundances of the two thermal components to vary independently. The resulting profiles are shown in Figure \ref{fig:1T_2T_untied}. In the innermost bins, the hot phase remains close to the tied result with a central Fe abundance of about $1.6-1.7 \, Z_{\odot}$, while the cool component seems to be metal-poor with $Z_{\mathrm{Fe,cold}} = 0.52 \pm 0.06 \, Z_{\odot}$ within the innermost $\sim 5$~kpc. An even lower central metallicity of the cold phase was obtained using \textit{Chandra} ACIS-S data fitted using SPEXACT 3.08.01, reaching $Z_{\mathrm{Fe,cold}} = 0.29 \pm 0.05 \, Z_{\odot}$, while a multi-metallicity fit using \textit{XMM-Newton} EPIC MOS gives slightly higher, but still sub-Solar value of $Z_{\mathrm{Fe,cold}} = 0.84 \pm 0.18 \, Z_{\odot}$.

The low Fe abundance of the cool component should nevertheless be interpreted with caution. This component is constrained only to the innermost bins; it is not deprojected and represents an asymmetric structure associated with the plume rather than a spherical shell. Moreover, the cool phase may itself be multi-phase, so modelling it with a single-temperature component could introduce an Fe-L bias and drive the inferred abundance away from the true value\footnote{We note that modelling the cold component itself using a \texttt{gadem} component produced comparable central Fe abundance estimates.}. Resonance scattering may provide another source of systematic uncertainty. Although its impact on the abundance of the hotter, volume-filling phase appears to be small (Figure \ref{fig:RS}), the cool phase may be more susceptible to such effects because its spectrum is strongly dominated by Fe-L emission. Given the asymmetric geometry of the plume, however, these effects cannot be reliably quantified with the present data. It would therefore be premature to conclude that the coolest X-ray-emitting gas is intrinsically metal-poor.

If the low abundance of the cool component is physical, at least two possibilities remain open. One is that this gas condensed from lower-metallicity material originating at much larger radii, where the absolute metallicity is sub-Solar, and subsequently sank into the cluster centre. The other is that the cool phase traces low-entropy gas entrained by rising X-ray cavities from earlier AGN activity, with metals cooling out of the X-ray-emitting phase and getting depleted into dust more efficiently than the surrounding plasma. The present data do not allow these scenarios to be distinguished, but they both point to a more complex chemical structure in the central few~kpc than can be captured by a single abundance assigned to the entire core.

\section{Conclusions}

We have revisited archival \textit{Chandra} and \textit{XMM-Newton} observations of the Centaurus cluster and compared the resulting deprojected Fe abundance profiles with recent XRISM Resolve measurements. The main conclusions can be summarised as follows.

\begin{itemize}
    \item Using a deprojected two-temperature model together with updated atomic data and a \texttt{projct}-based deprojection, the central Fe abundance increases to values broadly consistent, within uncertainties, with the XRISM Resolve measurements. This suggests that a large part of the classical deep central Fe dip in Centaurus was related to unresolved multi-temperature structure and to the details of the spectral modelling.

    \item The most robust feature of the metallicity profile is the strong off-centre Fe peak of $\sim 3$ Solar at $r \sim 15$~kpc. This peak is recovered in both \textit{Chandra} and \textit{XMM-Newton} data, is present on both the eastern and western sides of the cluster, and appears less sensitive to modelling choices than the absolute Fe abundance in the innermost bin. The sector-resolved profiles further show that the western metal-rich region remains elevated to larger radii than the eastern one.

    \item Even after reducing the Fe-bias, a residual central Fe drop by a factor of $\sim 2$ remains between the off-centre peak at $r \sim 15$~kpc and the innermost few~kpc. This behaviour is recovered across the different fitting approaches, deprojection methods, atomic databases, and both \textit{Chandra} and \textit{XMM-Newton} instruments. Although the absolute Fe abundance in the central bins remains method-dependent, the residual decline appears robust.

    \item Allowing the two thermal components to have independent Fe abundances suggests a more complex chemical structure in the central few~kpc. In the innermost $\sim 5$~kpc, the hot, volume-filling phase retains an Fe abundance of $\sim 1.6 - 1.7\,Z_{\odot}$, close to the result obtained when the abundances are tied. In contrast, the cool X-ray-emitting component associated with the plume-like structure is fitted with a substantially lower, sub-Solar Fe abundance: $Z_{\mathrm{Fe,cold}} = 0.52 \pm 0.06\,Z_{\odot}$ with \textit{Chandra} and AtomDB 3.1.3. However, the abundance of the cool component is subject to substantial systematic uncertainties related to its asymmetric geometry, possible multi-temperature structure, and resonance scattering. It is therefore premature to conclude that the coolest X-ray-emitting gas is intrinsically metal-poor.

    \item Resonance scattering can contribute modestly to the apparent central Fe decrease. For a velocity broadening of $120$~km\,s$^{-1}$, it decreases the recovered central Fe abundance by approximately $13\%$ and increases it by approximately $11\%$ near $r \sim 15$~kpc. Similar results are obtained for velocity broadening values of $90$ and $60$~km\,s$^{-1}$, showing that the effect is too small to explain the observed factor of $\sim 2$ decrease and that the \textit{Chandra} data are not highly sensitive to resonance scattering. Dust depletion and the redistribution of enriched gas by AGN activity and sloshing may also contribute to the intrinsic abundance structure.
\end{itemize}

Future spatially resolved micro-calorimeter observations, such as NewAthena or HUBS, especially those covering the soft X-ray band, will be needed to determine how much of the remaining central decline is due to true abundance structure, how much is caused by resonance scattering and other residual biases, and whether the cool and hot phases in the Centaurus core are genuinely chemically distinct.

\section*{Acknowledgements}

T.P., N.W. and L.S. were supported by GACR grant 21-13491X. SRON Netherlands Institute for Space Research is financially supported by NWO. This research has made use of data obtained from the Chandra Data Archive provided by the Chandra X-ray Center (CXC). Based on observations obtained with \textit{XMM-Newton}, an ESA science mission with instruments and contributions directly funded by ESA Member States and NASA.

\section*{Data availability}

The final data products in this article are available on request to the corresponding author. The Chandra data used in this work are available through the Chandra Data Collection (CDC) DOI: \href{https://doi.org/10.25574/cdc.653}{doi:10.25574/cdc.653}. The \textit{XMM-Newton} data (ObsID 0406200101) are available from the XMM-Newton Science Archive.

\bibliographystyle{mnras}
\bibliography{example} 

\appendix

\section{Appendix}

\begin{figure}
    \centering
    \includegraphics[width=\linewidth]{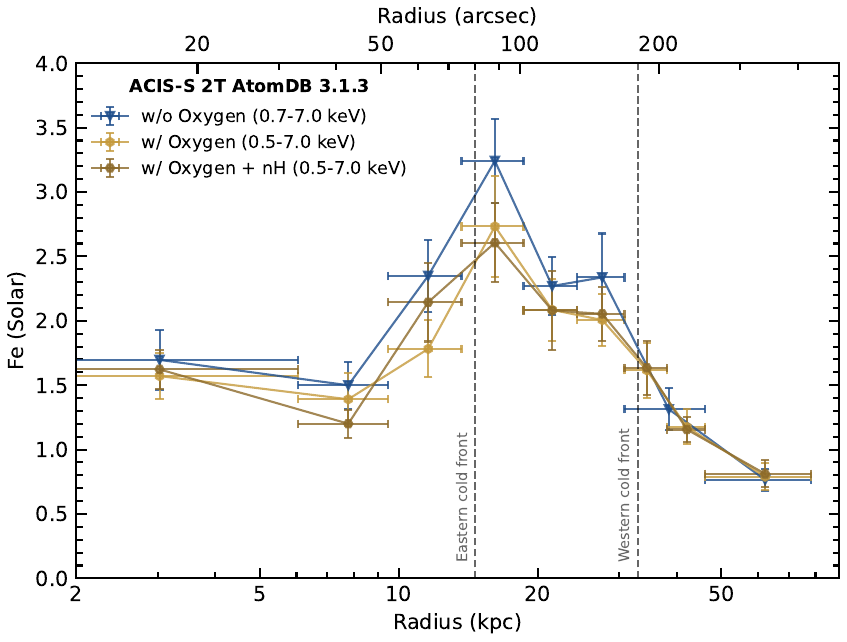}
    \caption{Iron metallicity profiles obtained using \textit{Chandra} data fitted with a 2T model using AtomDB 3.1.3. The profiles show how the choice of a lower energy limit when fitting the \textit{Chandra} data, as well as the possibility of increased central absorption, affects the estimated abundances. We compare profiles obtained for: energy band of $0.7-7.0$~keV with oxygen metallicity tied to iron, energy band of $0.5-7.0$~keV with oxygen metallicity untied from iron, and energy band of $0.5-7.0$~keV with untied oxygen and free central $N_{\text{H}}$ of an additional \texttt{zphabs} component corresponding to intrinsic absorption.}
    \label{fig:band_nH}
\end{figure}

\begin{table}
\centering
\caption{Original and cleaned exposure times of NGC\,4696 archival \textit{Chandra} ACIS-S and \textit{XMM-Newton} EPIC MOS\,/\,pn observations.}
\begin{tabular}{crcc}
\hline
Instrument & OBSID & Exposure (ks) & Clean exposure (ks) \\
\hline
ACIS-S      & 504        & 31.8  & 30.9 \\
            & 4954       & 89.1  & 87.5 \\
            & 4955       & 44.7  & 44.5 \\
            & 5310       & 49.3  & 49.2 \\
            & 16223      & 179.0 & 179.0 \\
            & 16224      & 42.3  & 42.2 \\
            & 16225      & 30.1  & 30.1 \\
            & 16534      & 55.4  & 55.4 \\
            & 16607      & 45.7  & 45.5 \\
            & 16608      & 34.1  & 34.1 \\
            & 16609      & 82.3  & 82.3 \\
            & 16610      & 17.3  & 17.3 \\
\hline
EPIC MOS1 & 0406200101 & 124.3 & 104.0 \\
EPIC MOS2 &            &       & 109.9 \\
EPIC pn   &            &       & 86.2 \\
\hline
\end{tabular}
\label{tab:ngc4696_exposures}
\end{table}

\begin{table}
\centering
\caption{Extraction regions. The outer \textit{Chandra} annuli (10--13) consist of two opposite sectors of the given width.}
\setlength{\tabcolsep}{4pt}
\begin{tabular}{ccccc}
\hline
Annulus & $r_{\mathrm{in}} - r_{\mathrm{out}}$ & $r_{\mathrm{in}} - r_{\mathrm{out}}$ & \textit{Chandra} & \textit{XMM-Newton} \\
 & (arcsec) & (kpc) & geometry & geometry \\
\hline
1  & 0 -- 18.5      & 0 -- 3.4     & full annulus & full annulus \\
2  & 18.5 -- 33.1   & 3.4 -- 6.1   & full annulus & full annulus \\
3  & 33.1 -- 51.8   & 6.1 -- 9.5   & full annulus & full annulus \\
4  & 51.8 -- 74.7   & 9.5 -- 13.7  & full annulus & full annulus \\
5  & 74.7 -- 102  & 13.7 -- 18.6 & full annulus & full annulus \\
6  & 102 -- 133 & 18.6 -- 24.4 & full annulus & full annulus \\
7  & 133 -- 169 & 24.4 -- 30.8 & full annulus & full annulus \\
8  & 169 -- 208 & 30.8 -- 38.1 & full annulus & full annulus \\
9  & 208 -- 252 & 38.1 -- 46.1 & full annulus & full annulus \\
10 & 252 -- 300 & 46.1 -- 54.9 & $2 \times 115^{\circ}$ & full annulus \\
11 & 300 -- 361 & 54.9 -- 66.1 & $2 \times 90^{\circ}$  & full annulus \\
12 & 361 -- 428 & 66.1 -- 78.3 & $2 \times 70^{\circ}$  & full annulus \\
13 & 428 -- 500 & 78.3 -- 91.5 & $2 \times 60^{\circ}$  & full annulus \\
\hline
\end{tabular}
\label{tab:annuli}
\end{table}

\begin{figure*}
    \centering
    \includegraphics[width=1\linewidth]{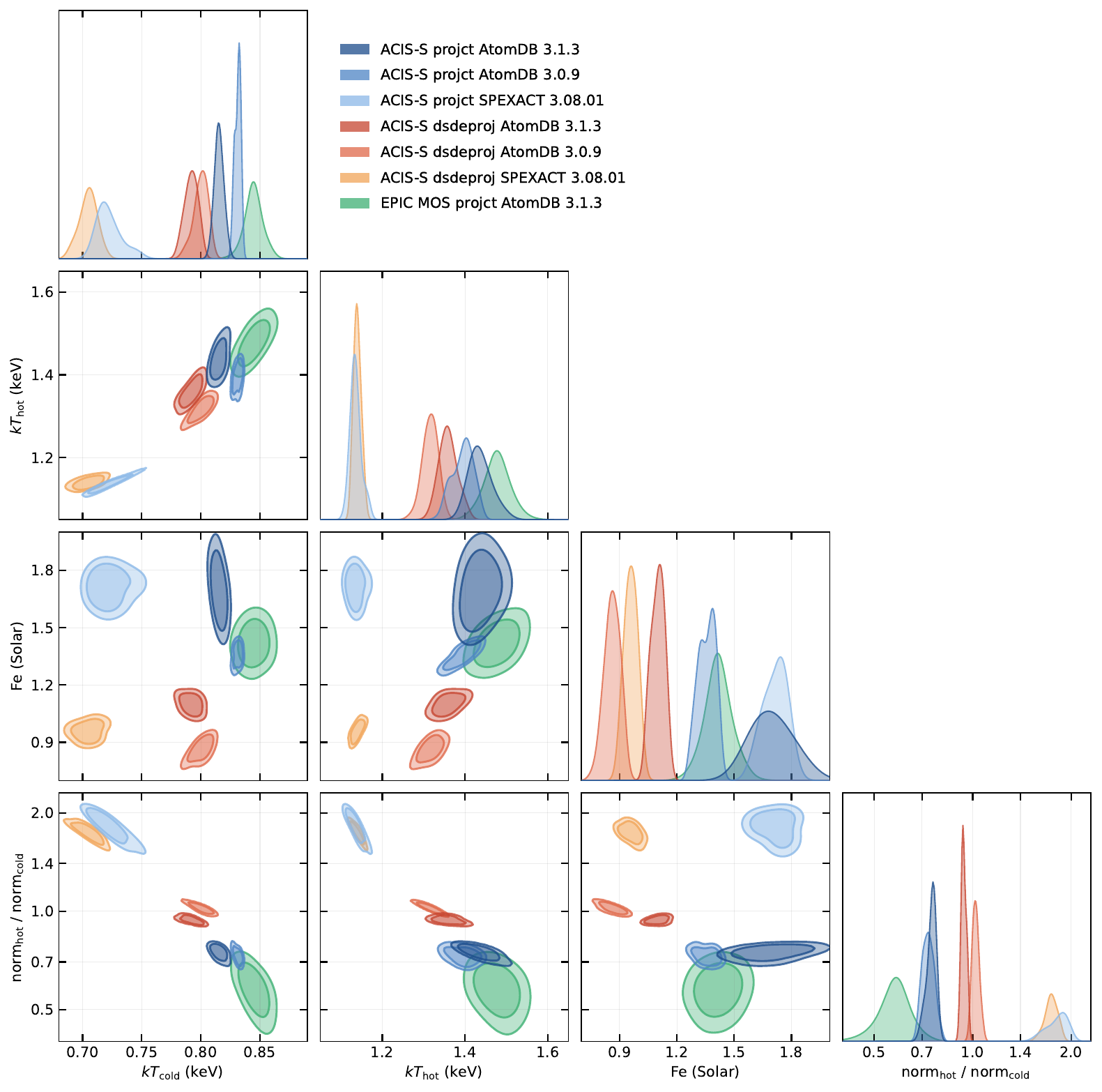}
    \caption{Contours representing 68\% and 90\% credible intervals of the following parameters of the innermost radial bin: temperature of the colder plume-like component ($kT_{\text{cold}}$), temperature of the hotter volume-filling component ($kT_{\text{hot}}$), iron metallicity of both components (Fe), and ratio of norms of hot and cold components ($\text{norm}_{\text{hot}} / \text{norm}_{\text{cold}}$). We compare posteriors of the following configurations (same configurations as used in Figure \ref{fig:fe_methods}) of data, atomic database, and projection method: Chandra ACIS-S AtomDB 3.1.3, Chandra ACIS-S AtomDB 3.0.9, Chandra ACIS-S SPEXACT 3.08.01, EPIC MOS AtomDB 3.1.3, Chandra ACIS-S dsdeproj AtomDB 3.1.3, Chandra ACIS-S dsdeproj AtomDB 3.0.9, and Chandra ACIS-S dsdeproj SPEXACT 3.08.01.}
    \label{fig:corner_all}
\end{figure*}

\begin{figure*}
\centering
\includegraphics[width=1\linewidth]{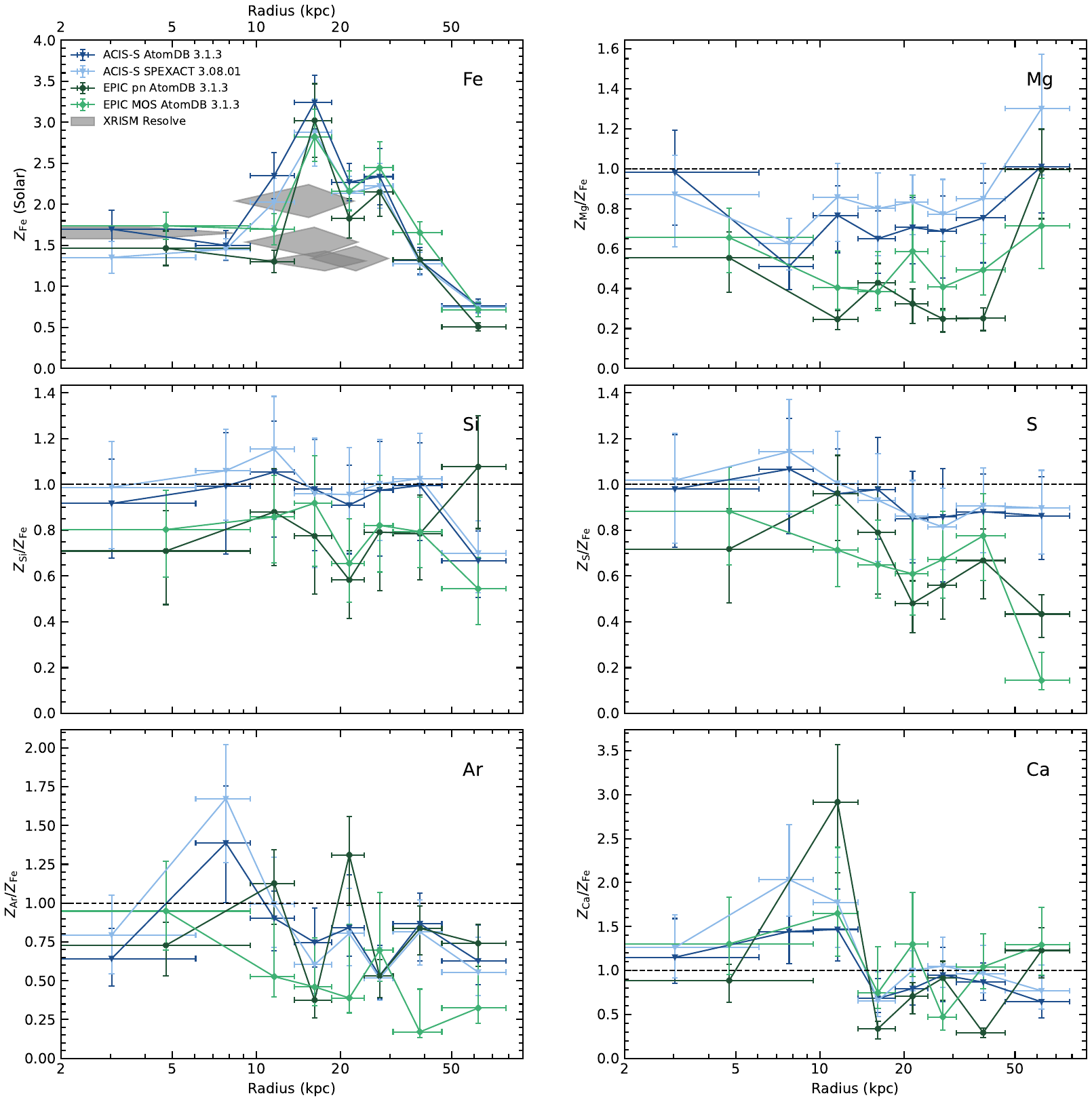}
\caption{Abundance profiles of all heavier elements identified in the \textit{Chandra} and \textit{XMM-Newton} spectra and fitted separately: iron (Fe), magnesium (Mg), silicon (Si), sulphur (S), argon (Ar), and calcium (Ca). The iron profile is shown as an absolute abundance, while the profiles of the other elements are shown relative to Fe. The profiles compare estimates obtained with \textit{Chandra} using AtomDB versions 3.1.3 and 3.0.9, and SPEXACT 3.08.01, as well as \textit{XMM-Newton} EPIC MOS and pn data.}
\label{fig:profile_elements}
\end{figure*}

\begin{figure*}
    \centering
    \includegraphics[width=0.49\linewidth]{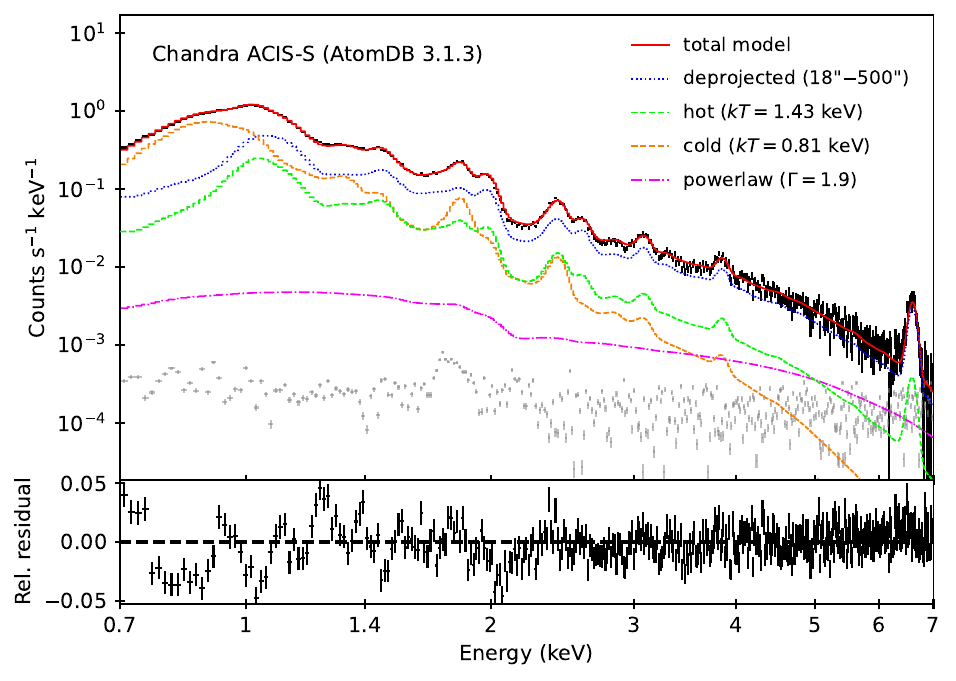}
    \includegraphics[width=0.485\linewidth]{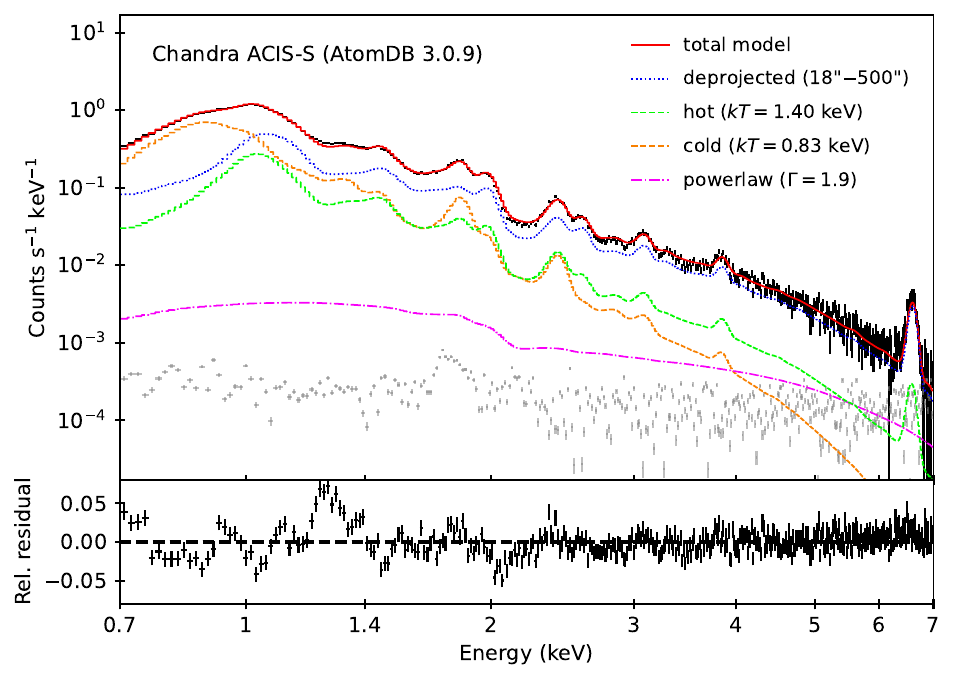}
    \includegraphics[width=0.49\linewidth]{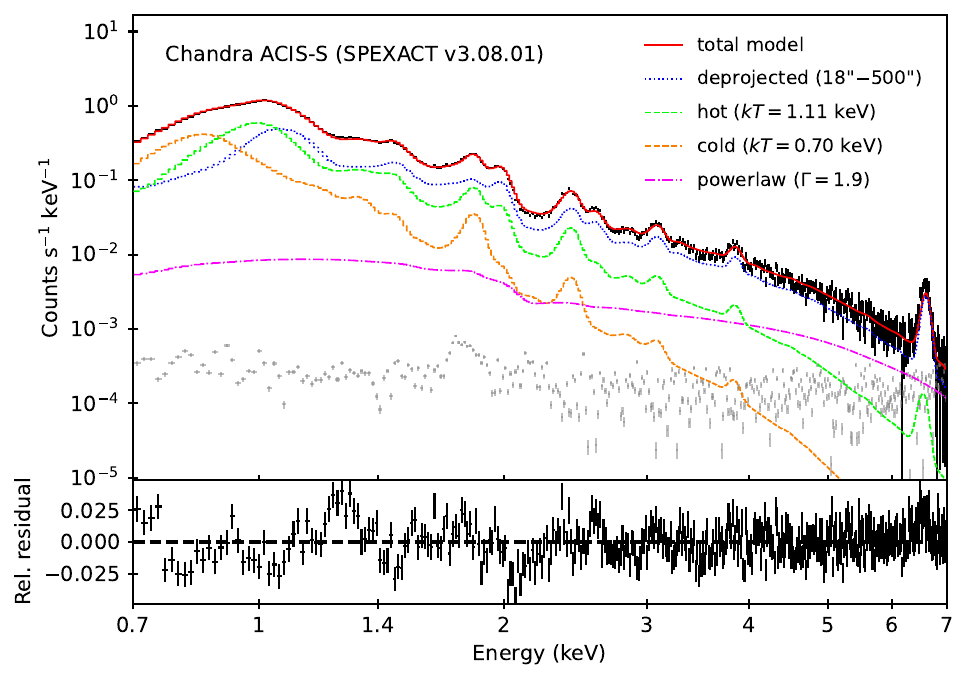}
    \includegraphics[width=0.485\linewidth]{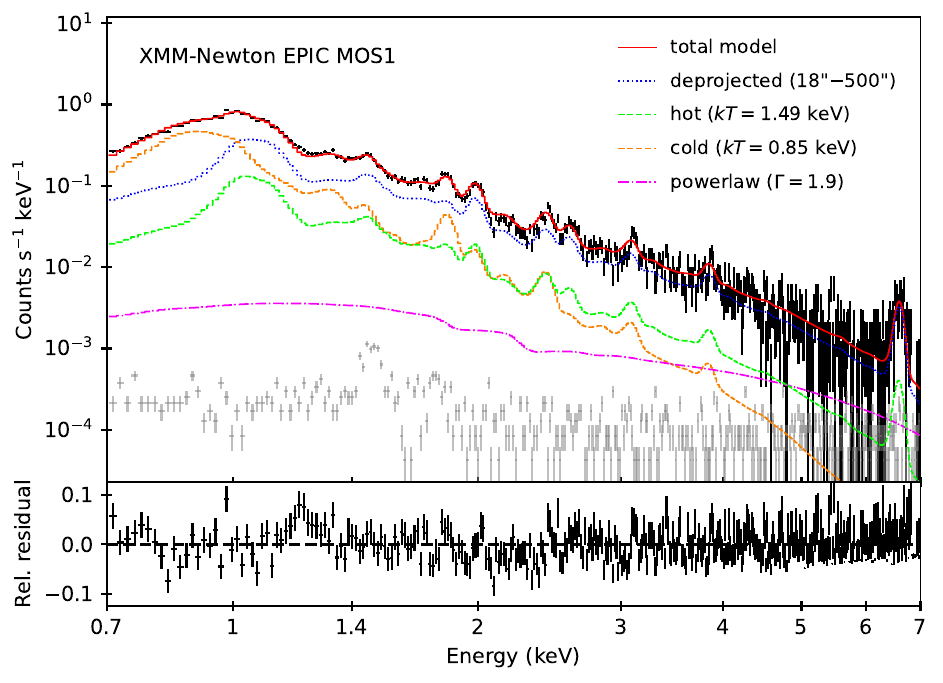}
    \includegraphics[width=0.49\linewidth]{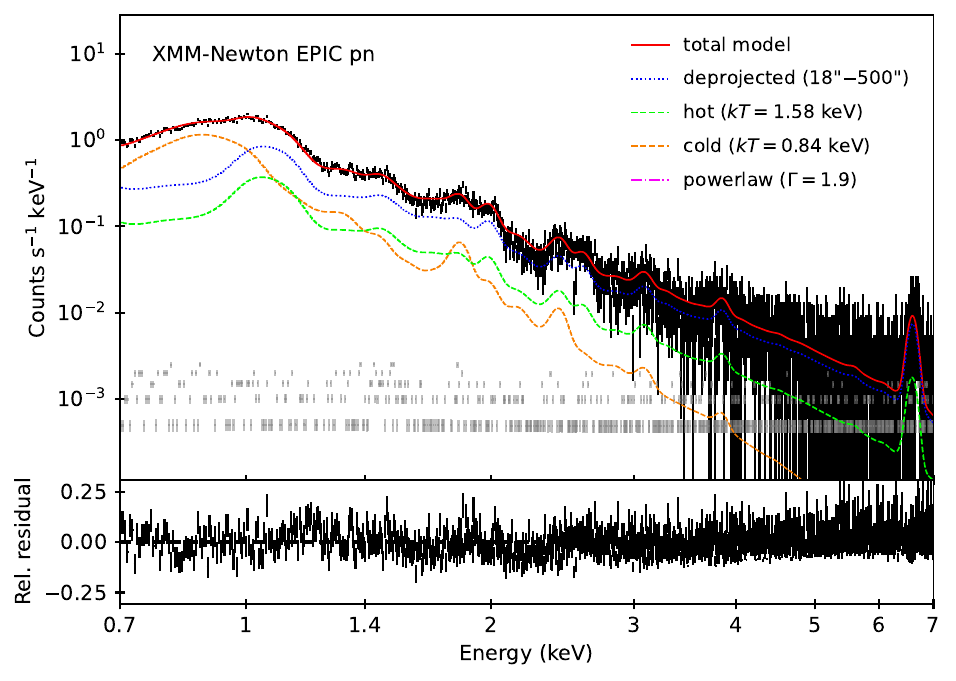}
    \includegraphics[width=0.485\linewidth]{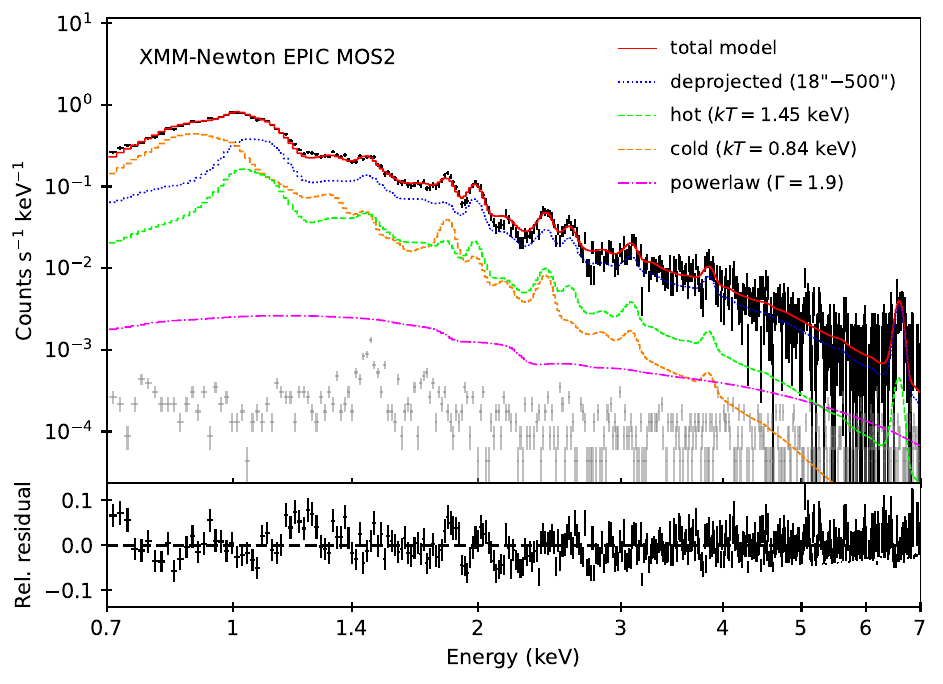}
    \caption{Spectra of the innermost radial bin (central 18.5 arcsec) for individual X-ray instruments used in the analysis: \textit{Chandra} ACIS-S with AtomDB 3.1.3 (\textit{upper left}), \textit{Chandra} ACIS-S with AtomDB 3.0.9 (\textit{upper right}), \textit{Chandra} ACIS-S with SPEXACT 3.08.01 (\textit{centre left}), \textit{XMM-Newton} EPIC MOS1 (\textit{centre right}), \textit{XMM-Newton} EPIC pn (\textit{lower left}), and \textit{XMM-Newton} EPIC MOS2 (\textit{lower right}).}
    \label{fig:spectra}
\end{figure*}

\bsp	
\label{lastpage}
\end{document}